\documentclass{article}

\usepackage{microtype}
\usepackage{graphicx}
\usepackage{booktabs} 

\usepackage{float}
\usepackage{hyperref}

\PassOptionsToPackage{noend}{algorithmic}
\usepackage[preprint]{mlsys2025}
\usepackage{amsmath}
\usepackage{amssymb}
\providecommand{\longc}[1]{\ifvmode\noindent\fi{\color{blue}#1}}
\renewcommand{\algorithmiccomment}[1]{\hfill\(\triangleright\) #1}
\usepackage{pifont}
\hypersetup{pdfsubject={Preprint}}

\mlsystitlerunning{DepthPivot}

\begin{document}

\twocolumn[
\mlsystitle{DepthPivot: Moving the Prefill\texorpdfstring{--}{-}Decode Boundary in LLM Serving}

\begin{mlsysauthorlist}
\mlsysauthor{Hao Zhou}{polimi}
\mlsysauthor{Long Zhou}{unitn}
\mlsysauthor{M\"{e}m\"{e}dhe Ibrahimi}{polimi}
\mlsysauthor{Sebastiano Miano}{nv}
\mlsysauthor{Xin Zhang}{polimi}
\mlsysauthor{Zheng Zhang}{polimi}
\mlsysauthor{Francesco Musumeci}{polimi}
\mlsysauthor{Massimo Tornatore}{polimi}

\end{mlsysauthorlist}

\mlsysaffiliation{polimi}{Politecnico di Milano, Milan, Italy}
\mlsysaffiliation{unitn}{University of Trento, Trento, Italy}
\mlsysaffiliation{nv}{Nvidia}
\mlsyscorrespondingauthor{Long Zhou}{long.zhou@unitn.it}
\mlsyspreprintaffiliations

\mlsyskeywords{LLM Serving, Prefill-Decode Disaggregation}

\vskip 0.3in

\begin{abstract}

Prefill-Decode (PD) disaggregation is used to run the two phases of LLM serving on separate GPU pools, but each request is handed off to the decode pool only after the final model layer. Thus, prompt computation is entirely performed on the prefill GPUs, which become a queueing bottleneck under bursty workloads, while decode GPUs retain spare capacity. Existing systems reorder requests, redirect them, or split prompts by tokens, but none considers splitting a single request across the GPU pools by layer. We present \textit{DepthPivot}, which moves the handoff boundary to an intermediate layer based on the current load of both GPU pools, so decode GPUs run the remaining layers alongside ongoing decoding. Specifically, an online controller adapts the split to the load of both prefill and decode GPU pools, and a decode-side scheduler chooses the chunk size for the remaining prompt computation based on the Time-Per-Output-Token (TPOT) margins of active decode requests. We implement \textit{DepthPivot} on vLLM and evaluate it on production-derived and synthetic traces across two 4-GPU testbeds and models ranging from 4B to 24B; across 19 settings, it improves global Service-Level-Objective (SLO) attainment over the strongest baseline by a median of \(23\) and up to \(44\) percentage points. We will release the source code to support reproducibility and further investigations.
\end{abstract}
]



\printAffiliationsAndNotice{} 

\section{Introduction}
\label{sec:introduction}

When a large language model (LLM) serves an inference request, the computation proceeds in two phases with different execution requirements: a compute-bound \textit{prefill} phase that processes the prompt, and a memory-bound \textit{decode} phase that generates the remaining output tokens. During prefill, a GPU performs the \emph{prompt computation}, defined as processing all prompt tokens through every model layer to produce the first output token and the per-layer Key-Value (KV) cache consumed by subsequent attention operations. For long prompts, this full forward pass can occupy a GPU for seconds and dominate Time-to-First-Token (TTFT). Decode, in contrast, generates output tokens one at a time, and each step performs little computation relative to the memory it must read. Serving systems therefore batch the decode steps of many requests together, so each request receives its next token only after the entire batch step completes. As a result, if a long prefill is added to the same batch, every active request waits longer for its next token, increasing its Time-Per-Output-Token (TPOT).

Prefill-Decode (PD) disaggregation has been proposed to mitigate this interference by running the two phases (prefill and decode) on separate GPU pools and sending the KV cache from the prefill pool to the decode pool~\cite{distserve,splitwise,mooncake}. This design protects decoding from long prefills, but it fixes the handoff boundary between the two GPU pools at the last layer: a prefill GPU always runs all layers of every prompt, so all prompt computation stays on the prefill pool regardless of load. Under bursty workloads with long prompts, the prefill queue grows and requests experience higher TTFT even though the decode pool has spare computing resources.

More recent systems add flexibility to request scheduling and placement. Deadline-aware schedulers reorder requests~\cite{qlm,niyama,scorpio}, while prefill-placement policies route whole prefill requests to either GPU pool, allowing decode GPUs to process prefill alongside ongoing decoding~\cite{kairos,wang2025prefill}. All of these mechanisms change request order or placement, but still consider the full-depth prefill as executed in the same GPU pool. They can choose which pool runs a request's prefill, but cannot change how its prompt computation is divided between different pools.


This paper argues that the handoff boundary between the two pools, which standard PD fixes after the final layer, can be moved to any layer and should be chosen at runtime. Specifically, we let the prefill GPU run the prompt through the first layers (the \emph{prefix}) and send the resulting hidden states and KV cache to the decode GPU, which runs the remaining layers (the \emph{suffix}) and then decodes the request. Decode GPUs thus also perform part of the prefill, rather than only generating tokens. 
Moving the boundary earlier shifts more prompt computation to the decode GPUs, using their spare compute to shorten the prefill queue during bursts. However, shifting too much work can delay ongoing decoding. The preferred split depends on the load of both pools and varies across workloads (Sec.~\ref{sec:background}), so a split tuned once offline may not work well for all of them.

Dividing a request's prompt computation across the two pools raises three challenges.  First, the handoff must limit the TTFT increase caused by waiting for the hidden states entering the first suffix layer and the prefix-layer KV cache to reach the decode GPU, even as the cache grows with prompt length. Second, suffix execution shares the decode GPU with ongoing decoding, so it can delay the next token of active decode requests, which is the interference that PD was designed to avoid. Third, the best split depends on the current load of both pools, which changes over time with the arrival rate and lengths of incoming requests.

We present \textit{DepthPivot}, a disaggregated LLM serving system that splits each request's prefill by layer and runs the rest on decode GPUs alongside decoding, using their remaining compute to relieve the prefill bottleneck (Figure~\ref{fig:depthpivot-architecture}). To make this sharing work, \textit{DepthPivot} hides the handoff behind computation, uses a \emph{decode-side scheduler} to protect the TPOT of active decode requests, and uses a \emph{split controller} to set the split based on load in both pools. On the prefill GPU, \textit{feasibility-first earliest-deadline-first} (FF-EDF) dispatches the feasible request with the earliest TTFT deadline, and \emph{preemption} pauses an ongoing prefill so that requests that must be served immediately can start, then resumes it later.
 
We implement \textit{DepthPivot} on vLLM~\cite{vllm} and evaluate it across 19 settings, each combining a model, workload, and GPU configuration at multiple request rates. \textit{DepthPivot} improves global SLO attainment, the fraction of requests meeting both TTFT and TPOT targets, by a median of 23 and up to 44 percentage points over the strongest baseline (averaged over request rates).

This paper makes the following contributions:
\begin{list}{\textbullet}{\setlength{\leftmargin}{1em}\setlength{\labelwidth}{0.6em}\setlength{\labelsep}{0.4em}\setlength{\itemsep}{0pt}\setlength{\parsep}{0pt}\setlength{\topsep}{1pt}\setlength{\partopsep}{0pt}\setlength{\parskip}{1pt}}
    \item We introduce a runtime-chosen handoff boundary that splits each request's prefill by layer between the two pools, letting decode GPUs absorb prefill work.
    \item We coordinate the split controller and the decode-side scheduler to adjust the split and chunk size as load changes, relieving the prefill bottleneck as far as decoding allows.
    \item We implement FF-EDF with preemption so that requests that must be served immediately can start without waiting for an ongoing prefill.
\end{list}

\section{Background and Motivation}
\label{sec:background}

In this section, we motivate the need for a movable handoff boundary in PD disaggregation. We first review standard PD disaggregation and explain why its fixed handoff cannot shift prompt computation from an overloaded prefill pool to a decode pool with spare compute (see Sec.~\ref{sec:background:pd}). We then show how transformer depth enables a finer-grained division of prompt computation between the two pools and show why workload variation requires an adaptive split (Sec.~\ref{sec:background:axis}).

\begin{figure}[t]
    \centering
    \includegraphics[width=0.8\linewidth]{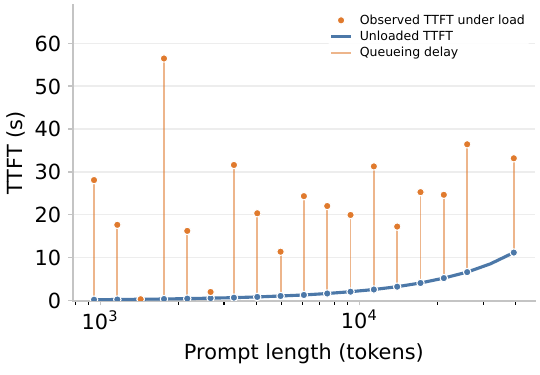}%
    \vspace{-1.2em}
    \caption{Queueing delay under standard PD on ToolAgent, shown by the vertical gap between observed and unloaded TTFT.}
    \label{fig:queue}
    \vspace{-12pt}
\end{figure}

\subsection{PD Disaggregation and Prefill Queueing}
\label{sec:background:pd}

Consider an LLM with \(L\) transformer layers and a request with an \(n\)-token prompt. \emph{Prefill} processes the prompt through all \(L\) layers to build a KV cache, which \emph{decode} uses to generate response tokens one at a time. Prefill is a long, compute-bound pass over the prompt, whereas decode runs short, memory-bound steps batched across requests.

When prefill and decode share a GPU, a long prefill can delay the next tokens of active decode requests. Chunked prefill~\cite{sarathi} is used to limit the number of tokens sharing the same GPU with decode, but does not eliminate the entire delay. Instead, PD
disaggregation~\cite{distserve} assigns prefill and decode to separate GPU pools. After a prefill GPU completes a
prompt, it transfers the resulting KV cache to a decode GPU, which continues by generating output tokens, one at a time.

In standard PD, the handoff always occurs after the execution of the last (i.e., the $L$-th) layer, when the full KV cache is transferred from the prefill pool to the decode pool. TTFT therefore includes prefill queueing, full prefill execution, KV transfer, and the first decode step.

\paragraph{Load imbalance becomes queueing delay.}
Bursty arrivals and heavy-tailed prompt lengths can build a long prefill queue, even while the decode GPUs remain underutilized. To quantify this effect, we serve the Mooncake ToolAgent trace~\cite{mooncake} with standard PD on one prefill and one decode GPU, running Qwen3-14B at $0.57$ requests/s. For each request, we compare its observed TTFT with its \emph{unloaded TTFT}, i.e., the TTFT it achieves when served alone, which we measure by sending requests to the same system one at a time. With no other requests present, the unloaded TTFT contains no queueing, so the gap between the two values is mainly the time the request spends in the prefill queue. Figure~\ref{fig:queue} shows both values across prompt lengths: queueing accounts for most of the TTFT. Overall, the median observed TTFT is $22.8\,\mathrm{s}$, about $16\times$ the unloaded TTFT of a median-length prompt.

\begin{figure}[htbp]
    \centering
    \includegraphics[width=0.8\linewidth]{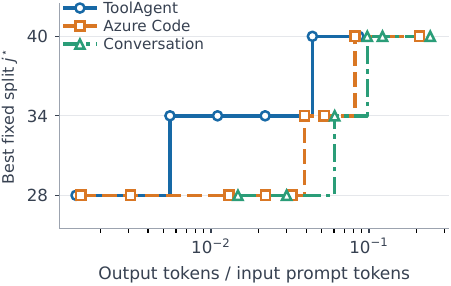}%
    \vspace{-1em}
\caption{Best fixed split \(j^\star\) vs.\ output-to-input token ratio (Qwen3-14B, one prefill and one decode GPU).}
    \label{fig:vary_j}
    \vspace{-12pt}
\end{figure}

\subsection{The Layer Axis}
\label{sec:background:axis}

The queueing in Figure~\ref{fig:queue} suggests moving part of the prefill work to the underutilized decode GPUs. Standard PD cannot do so, because the requirement of performing handoff after the last layer keeps each request’s entire prompt computation on the prefill pool. The layered structure of a transformer provides the missing control dimension. Layers can be run in sequence, and each layer takes as input only the hidden states produced by the layer before it. Once layers $[0,j)$ have processed a prompt, the \emph{boundary state}, i.e., the hidden states entering layer $j$, is therefore sufficient to run the remaining layers $[j,L)$ over the prompt, while the KV cache of layers $[0,j)$ is needed only later, when decoding begins. A request can thus be handed off at any layer $j$: the prefill GPU runs layers $[0,j)$, and the decode GPU runs layers $[j,L)$ to finish prefill and then decodes. We call $j$ the \emph{split}. Setting $j=L$ recovers standard PD, and $j=0$ runs the entire prefill on the decode GPU, as in whole-request deflection~\cite{kairos}.
An earlier split shortens the prefill queue, but it also adds work to the decode GPU. These extra layers run alongside ongoing decoding and slow down the active requests, as chunked prefill does on a shared GPU. The best split balances shorter prefill queueing against slower decoding.

\paragraph{Best split depends on the workload.}
Figure~\ref{fig:vary_j} shows, for each trace, the fixed split that achieves the highest global SLO attainment as the output-to-input token ratio varies. We use Qwen3-14B on one prefill and one decode GPU and vary the ratio by rescaling output lengths while keeping prompts and arrival times unchanged. As the ratio increases, the best split moves toward later layers. The reason is that longer outputs keep more requests decoding at the same time, which leaves the decode GPUs less spare capacity for prefill layers. The transition also occurs at different ratios across traces, which means that a fixed split tuned for one workload may perform poorly on another. These results motivate adapting the split online as the workload changes.

\section{DepthPivot Design}
\label{sec:design}
This section presents the design of \textit{DepthPivot}. We first give an overview of its components and the steps a request goes through (Sec.~\ref{sec:overview}). We then describe how the prefill GPU chooses which request to run next and when to preempt a running one (Sec.~\ref{sec:prefill}), how the split controller selects a split for each request (Sec.~\ref{sec:split}), how a request is handed off to the decode GPU after its prefix layers (Sec.~\ref{sec:handoff}), and how the decode GPU runs the remaining suffix layers alongside ongoing decoding (Sec.~\ref{sec:suffix}).


\begin{figure*}[t]
    \centering
    \includegraphics[width=0.9\textwidth]{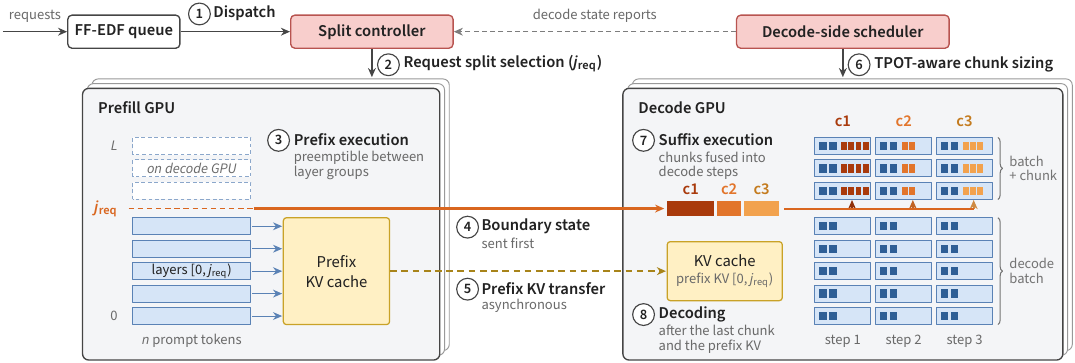}
    \vspace{-1em}
    \caption{\textit{DepthPivot} architecture. The split controller sets the
    split \(j_{\mathrm{req}}\) for each request; the decode-side scheduler sets the chunk
    size \(c\) at every decode step.
    The prefill GPU runs layers \([0,j_{\mathrm{req}})\) and sends the boundary state first and
    the prefix-layer KV cache asynchronously; the decode GPU runs the remaining
    layers in chunks fused into decode steps, then decodes the request.}
    \label{fig:depthpivot-architecture}
    \vspace{-12pt}
\end{figure*}

\subsection{System Overview}
\label{sec:overview}

\textit{DepthPivot} extends standard PD serving by dividing each request’s prompt computation between the prefill and decode GPUs at a layer chosen at runtime. It addresses the three challenges in Sec.~\ref{sec:introduction} through asynchronous handoff, decode-side scheduling, and online split control.

Figure~\ref{fig:depthpivot-architecture} follows a request through the system. A request first waits at the prefill GPU, where FF-EDF scheduling selects the next one to dispatch (\ding{172}, Sec.~\ref{sec:prefill}). At dispatch, the split controller (\ding{173}) assigns the request a split \(j_{\mathrm{req}}\), normally the controller's current candidate split \(j\) (Sec.~\ref{sec:split}). The prefill GPU then runs all prompt tokens through layers \([0,j_{\mathrm{req}})\) (\ding{174}), a pass that an urgent request can preempt between \emph{layer groups}, i.e., fixed blocks of consecutive layers.

Next, the prefill GPU sends the boundary state to the decode GPU (\ding{175}) and transfers the prefix-layer KV cache asynchronously (\ding{176}, Sec.~\ref{sec:handoff}). The decode-side scheduler splits the remaining prompt computation into chunks sized to fit the \emph{TPOT margin} of the active decode requests, i.e., how much longer each can wait for its next token (\ding{177}, Sec.~\ref{sec:suffix}). The decode GPU runs each chunk through layers \([j_{\mathrm{req}},L)\) in a \textit{fused step}, i.e., a decode step that also processes a suffix chunk (\ding{178}). Once the last suffix chunk has completed and the prefix-layer KV cache has arrived, the request decodes like any other (\ding{179}).

\subsection{FF-EDF and Preemption}
\label{sec:prefill}

Requests wait in a queue at the prefill GPU, and \textit{DepthPivot}
chooses which one to dispatch next with FF-EDF. At each dispatch, FF-EDF predicts when each waiting request would produce its first token if dispatched now. The request is feasible if this time is no later than its TTFT deadline (arrival time plus TTFT target). FF-EDF dispatches the feasible request with the earliest deadline (\ding{172}). Requests that can no longer meet their deadline are dispatched after all feasible requests, in deadline order~\cite{niyama}. The prediction uses the controller's cost estimates and the current candidate split.

Preemption complements FF-EDF by allowing urgent requests to interrupt an ongoing prefill (\ding{174}) between layer groups. Using the same cost estimates, it pauses a running request only when two main conditions hold. First, a waiting request would miss its deadline by waiting but is predicted to meet it if served immediately.
Second, the pause keeps the running request within its own deadline.
The paused request retains its boundary state and completed-layer KV cache and returns to the FF-EDF queue. It later resumes from the same
layer without recomputing its completed layers.

\subsection{Split Controller}
\label{sec:split}
The split controller adapts the split to current serving conditions. It maintains a candidate split \(j\) and updates it at each admission (i.e., at dispatch), using the prefill queue, measured service times, and the decode GPU's state reports. It moves the split earlier as the prefill queue grows if decode GPUs have spare capacity, and later when decode TPOT margins or KV-cache memory run short. Each request receives a split \(j_{\mathrm{req}}\) at admission (\ding{173}) and keeps it until it finishes. The prefill GPU runs the prompt through layers \([0,j_{\mathrm{req}})\) (\ding{174}) and produces the boundary state and the prefix-layer KV cache. The controller sets \(j_{\mathrm{req}}=L\) only when the candidate \(j\) is predicted to miss the TTFT target and standard PD is predicted to meet it. Sec.~\ref{sec:theory} gives the details.

\subsection{Boundary State and Handoff}
\label{sec:handoff}

For \(j_{\mathrm{req}}<L\), \textit{DepthPivot} hands off the boundary state and the prefix-layer KV cache to the decode GPU.
The decode GPU needs the boundary state immediately, because suffix execution starts from it. It needs the prefix-layer KV cache only later, when decoding begins. Suffix execution runs layers \([j_{\mathrm{req}},L)\) and builds their KV cache itself, so it never reads the prefix-layer KV cache.
\textit{DepthPivot} therefore transfers the boundary state first (\ding{175}) and sends the prefix-layer KV cache asynchronously (\ding{176}), so that its transfer overlaps
with suffix execution. The request starts token-by-token decoding (\ding{179}) once both suffix execution and the prefix-layer
KV transfer complete.

\subsection{Decode-Side Suffix Execution}
\label{sec:suffix}

After receiving the boundary state, the decode GPU completes layers
\([j_{\mathrm{req}},L)\) over the prompt. It processes the prompt as a
sequence of suffix chunks, and the decode-side scheduler chooses each chunk size at runtime (\ding{177}).

A fused step (\ding{178}) combines prefill and decode computation in the same batch and proceeds in two stages. First, the active decode requests execute layers
\([0,j_{\mathrm{req}})\). At layer \(j_{\mathrm{req}}\), the scheduled
\(c\)-token suffix chunk joins the batch. The decode and suffix tokens
then execute layers \([j_{\mathrm{req}},L)\) together. The fused batch
shares model-weight reads, while each request keeps its own attention
metadata and KV state.

The extra delay that a suffix chunk adds to the active decode requests
depends on three factors: the chunk size \(c\), the suffix depth
\(L-j_{\mathrm{req}}\), and the number of the request's prompt tokens before this chunk (its preceding context). These factors couple the split and the chunk size. For a fixed preceding context and TPOT margin, an earlier split increases the suffix depth and therefore reduces the largest chunk size that fits the margin.

Both decisions are made online at different timescales: the split controller updates \(j\) at each admission, and the
decode-side scheduler chooses \(c\) at each decode step
(Sec.~\ref{sec:theory}).

\section{Control Rules}
\label{sec:theory}

This section first introduces the runtime cost models and then presents the rules for split selection, per-request TTFT checking, and deadline-aware chunk sizing.

We write \(Q\) for the number of requests waiting at the prefill GPU. The controller uses the arrival rate \(\Lambda_P\) at this prefill GPU for prefill-side estimates.

\noindent
\textbf{Online cost models.}
\textit{DepthPivot} uses runtime measurements to fit separate cost models
for prefix execution, decode-only steps, and suffix execution. For a
prompt of \(n\) tokens, the time required by the prefill GPU to execute
layers \([0,j)\) is modeled as
\begin{equation}
  r_P(n)=a_1+a_2n,
  \qquad
  T_P(j,n)=a_0+jn\,r_P(n),
  \label{eq:prefill-cost}
\end{equation}
where \(a_0\) captures depth-independent per-request overhead and
\(r_P(n)\) is the fitted per-token, per-layer execution cost. Its
intercept \(a_1\) captures the length-independent component, while
\(a_2\) captures how this cost grows with prompt length.

The duration of a decode-only step is modeled as
\begin{equation}
  \widehat{T}_{\mathrm{dec}}(B,S)
  =
  \alpha+\beta B+\gamma S,
  \label{eq:decode-cost}
\end{equation}
where \(B\) is the active decode batch size and \(S\) is the sum of its
context lengths. To reduce the risk of underestimating a decode step,
the decode-side scheduler uses
\begin{equation}
  t_{\mathrm{risk}}
  =
  \widehat{T}_{\mathrm{dec}}(B,S)
  +
  \widehat{q}_{\mathrm{err}},
  \label{eq:risk-decode-cost}
\end{equation}
where \(\widehat{q}_{\mathrm{err}}\) is a high quantile of recent
prediction errors.

For a suffix chunk containing \(c\) prompt tokens, with suffix depth
\(k\) and preceding context length \(\mathrm{ctx}\), we model its
execution time as
\begin{equation}
  \varphi(c,k,\mathrm{ctx})
  =
  k\left[
    \kappa c
    +
    \kappa_c
    \left(
      c\,\mathrm{ctx}
      +
      \frac{c(c-1)}{2}
    \right)
  \right].
  \label{eq:suffix-cost}
\end{equation}
The coefficients \(\kappa\) and \(\kappa_c\) capture the
context-independent and causal-attention components of suffix execution
time, respectively. Fusing a suffix chunk into a decode step also
incurs a fitted fixed overhead \(\hat{s}\), giving
\begin{equation}
  \widehat{T}_{\mathrm{fused}}
  =
  \widehat{T}_{\mathrm{dec}}(B,S)
  +
  \hat{s}
  +
  \varphi(c,k,\mathrm{ctx}).
  \label{eq:fused-cost}
\end{equation}

\noindent
\textbf{Candidate split selection.}
Candidate splits lie on a fixed layer-group grid with group size \(g\)
and lower bound \(j_{\min}\). Let \(j^-<j\) denote the previous
shallower grid point, so that moving from \(j\) to \(j^-\) shifts the
prompt computation for \(g=j-j^-\) layers from the prefill GPU to the
decode GPU. 

\paragraph{Prefill-side benefit.}
Let \(\mu_1\) and \(\mu_2\) be exponentially weighted estimates of the
first two prompt-length moments. The controller estimates prefill load
as
\begin{equation}
  \rho_P(j)
  =
  \min\left(
    \rho_{P,\max},\;
    \frac{\Lambda_P}{1000}
    \left(
      a_0+ja_1\mu_1+ja_2\mu_2
    \right)
  \right),
  \label{eq:prefill-load}
\end{equation}
where \(\rho_{P,\max}<1\) bounds the busy-period estimate.
Approximating the \(Q+1\) prompts currently affected by the decision
using \(\mu_1\), their aggregate service time is
\begin{equation}
  W_Q=(Q+1)T_P(j,\mu_1).
  \label{eq:queue-time}
\end{equation}
The controller estimates the number of requests that will benefit
before the queue empties as
\begin{equation}
  \widehat{N}
  =
  (Q+1)
  +
  \frac{\Lambda_P W_Q}{1000(1-\rho_P(j))}.
  \label{eq:affected-requests}
\end{equation}
Using the admitted request's prompt length as representative, the
aggregate prefill-side benefit of moving from \(j\) to \(j^-\) is
\begin{equation}
  \mathrm{gain}
  =
  \widehat{N}\,g n\,r_P(n).
  \label{eq:split-gain}
\end{equation}

\paragraph{Decode-side cost.}
The added suffix work can delay active decode requests and
change the admitted request's predicted ready time. Let \(r_D(n)\) be
the average decode-side execution cost per prompt token and suffix
layer, \(N_c(j')\) the predicted number of chunks required to complete
the admitted request's suffix if it were assigned split \(j'\), and
\(\Delta T_{\mathrm{ready}}\) the change in its predicted ready time (when its suffix and KV transfer both finish)
when moving from \(j\) to \(j^-\). Because added suffix work delays
every active request on the destination decode GPU, the controller weights
it by \(\tilde{B}=\max(1,B)\), where \(B\) is the active decode batch
size of that GPU, and estimates the decode-side cost of the
move as
\begin{equation}
  \begin{split}
    \mathrm{pay}
    = \tilde{B} \Big[ g n\, r_D(n)
    + \hat{s}\big(N_c(j^-)-N_c(j)\big)^+ \Big]
    + \Delta T_{\mathrm{ready}},
  \end{split}
  \label{eq:split-pay}
\end{equation}
where \((x)^+ \triangleq \max(0,x)\).

The controller considers lowering \(j\) to
\(j^-\) when the estimated prefill-side benefit exceeds the decode-side
cost:
\begin{equation}
  \mathrm{gain}>\mathrm{pay}.
  \label{eq:split-rule}
\end{equation}
The move is applied only if the inequality holds at two consecutive request admissions and the decode-capacity and memory gates admit \(j^-\).

The controller also considers increasing the candidate split from
\(j\) to \(j^+>j\). It does not increase the split when the current request's elapsed
delay plus its predicted prefill time already exceeds its TTFT target.
Otherwise, the controller moves to \(j^+\) when
\begin{equation}
  \mathrm{pay}_{\mathrm{rev}}>0
  \qquad\text{and}\qquad
  \frac{\mathrm{gain}}{\widehat{N}}
  <
  \eta\,\mathrm{pay}_{\mathrm{rev}},
  \label{eq:split-increase}
\end{equation}
where \(\mathrm{pay}_{\mathrm{rev}}\) estimates the cost of keeping the
split at \(j\) rather than moving it to \(j^+\), and the release factor
\(\eta<1\) (\(0.5\) in our implementation) adds hysteresis. The controller moves to \(j^+\) only after these conditions hold at two consecutive request admissions.

\paragraph{Capacity and safety checks.}
Before any action that may add suffix work to the decode GPU,
the controller checks its predicted load:
\begin{equation}
  \rho_{\mathrm{dec}}
  +
  \max\left(
    \rho_{\mathrm{suffix}}^{\mathrm{model}}(j),
    \rho_{\mathrm{suffix}}^{\mathrm{obs}}
  \right)
  +
  \Delta\rho_D(j,j^-)
  <1.
  \label{eq:decode-capacity-gate}
\end{equation}
The three terms represent the current decode load, a conservative
estimate of the current suffix load, and the extra load caused by
decreasing the split.

The decode GPU also reports the smallest remaining TPOT margin among
active requests. If this margin becomes negative, the controller
immediately moves the split to \(j^+\), without waiting for the normal
two-admission confirmation. When available KV-cache memory is low, the controller
likewise moves the split to \(j^+\) and prevents further split
decreases until memory recovers.

\noindent
\textbf{Per-request split assignment.}
Let \(\Theta_i^{\mathrm{TTFT}}\) be the current request's TTFT target. After a normal decision
to keep or decrease \(j\), the controller compares the predicted TTFT
under the candidate split, \(\widehat{T}_{\mathrm{split}}\), with that
under standard PD, \(\widehat{T}_{\mathrm{PD}}\), and assigns
\begin{equation}
  j_{\mathrm{req}} =
  \begin{cases}
    L, & \widehat{T}_{\mathrm{split}} > \Theta_i^{\mathrm{TTFT}}
         \;\text{and}\;
         \widehat{T}_{\mathrm{PD}} \leq \Theta_i^{\mathrm{TTFT}}, \\[1mm]
    j, & \text{otherwise}.
  \end{cases}
  \label{eq:request-split}
\end{equation}

\noindent
\textbf{Suffix chunk size selection.}
For a request assigned \(j_{\mathrm{req}}\), let
\(k=L-j_{\mathrm{req}}\) be its suffix depth. When \(k=0\), the request uses standard PD and bypasses chunk sizing. Otherwise, the scheduler chooses the largest chunk that fits the TPOT margin of every active decode request.

For each active decode request \(i\), \textit{DepthPivot} sets the
next-token deadline so that its average TPOT stays within its target
\(\Theta_i^{\mathrm{TPOT}}\). If \(i\) produced its first token at \(t_i^0\) and has produced \(e_i\) tokens since, the deadline is
\begin{equation}
  d_i=t_i^0+(e_i+1)\,\Theta_i^{\mathrm{TPOT}}-\bar{t}_{\mathrm{dec}},
  \label{eq:token-deadline}
\end{equation}
where \(\bar{t}_{\mathrm{dec}}\) is the recent decode-step time.
Let \(F\) be the maximum number of active decode requests included in one fused step and \(\mathrm{pos}_i\) the number of decode requests ahead of \(i\).
The estimated number of fused steps until \(i\) is served is
\begin{equation}
  \sigma_i
  =
  1+
  \left\lfloor
    \frac{\mathrm{pos}_i}{F}
  \right\rfloor.
  \label{eq:steps-until-service}
\end{equation}
At time \(t\), the scheduler estimates that request \(i\) requires
\(\sigma_i t_{\mathrm{risk}}\) of decode time before its next token. Its TPOT margin is available for suffix work:
\begin{equation}
  \mathrm{credit}_i
  =
  \max\left(
    0,\,
    d_i-t-\sigma_i t_{\mathrm{risk}}
  \right).
  \label{eq:deadline-credit}
\end{equation}
Let \(\mathcal{I}\) be the set of active decode requests with a TPOT target. After accounting for the fixed fusion overhead, the time budget for the next suffix chunk is
\begin{equation}
  R
  =
  \min_{i\in\mathcal{I}}
  \mathrm{credit}_i
  -
  \hat{s}.
  \label{eq:chunk-budget}
\end{equation}
If \(\mathcal{I}=\varnothing\), the scheduler sets \(R=\infty\). If
\(R\leq0\), no suffix chunk is added. For \(R>0\), the scheduler
uses the suffix-cost model to find the largest chunk size
whose predicted execution time does not exceed \(R\):
\begin{equation}
  c^\star
  =
  \sup\left\{
    x\geq0
    \,\middle|\,
    \varphi(x,k,\mathrm{ctx})\leq R
  \right\}.
  \label{eq:chunk-continuous}
\end{equation}

Let \(c_{\mathrm{rem}}\) be the number of remaining prompt tokens,
\(C_{\max}\) the maximum chunk size, \(W_{\max}\) the maximum
layer-token work per chunk, \(C_{\mathrm{warm}}\) a warm-up chunk-size limit used until the suffix-cost model has enough observations, and \(q\) the chunk-size granularity. The scheduler determines the chunk size as follows:
\begin{equation}
  \begin{aligned}
    c_{\mathrm{align}}
    &=
    q\left\lfloor
      \frac{
        \min\left\{
          c^\star,\,
          W_{\max}/k,\,
          C_{\max},\,
          C_{\mathrm{warm}}
        \right\}
      }{q}
    \right\rfloor,\\
    c
    &=
    \min\left\{
      c_{\mathrm{rem}},
      c_{\mathrm{align}}
    \right\}.
  \end{aligned}
  \label{eq:admitted-chunk}
\vspace{-0.5em}
\end{equation}

If the remaining prompt fits within \(c_{\mathrm{align}}\), or is shorter than \(q\) and fits within \(c^\star\), the scheduler adds it in full, even if its size is not a multiple of \(q\).

\noindent
\textbf{Online estimation and safeguards.}
All control parameters are the same for every model, testbed, and workload; only the initial cost-model coefficients are profiled once per host. The prefill model starts from these values, weighted as one observation, and is updated after each completed prefill.  The controller also occasionally tests other candidate splits to collect measurements, subject to the same capacity and memory checks. If no suffix chunk satisfies the current constraints, the scheduler defers the suffix request and considers another waiting request. To prevent indefinite starvation, it may eventually add a minimum-sized chunk. This fallback may exceed the predicted TPOT margin, but it still respects the token, work, and KV-cache memory limits.

\section{Implementation}
\label{sec:impl}

We implement \textit{DepthPivot} on vLLM~\cite{vllm}, adding
support for layer-range execution, online split control, and cross-GPU
state transfer; we also adopt the per-layer CUDA graphs of Layered
Prefill~\cite{layeredprefill}. These changes comprise approximately 8K lines
of code across the execution engine, controller, and transport layer.

\noindent\textbf{Runtime integration.}
A deployment consists of \(N_P\) prefill ranks and \(N_D\) decode
ranks, one GPU per rank. \textit{DepthPivot} retains the base runtime's continuous-batching scheduler, paged KV cache, and block manager on every rank.

Boundary states and KV caches are transferred with NCCL, while request
headers, acknowledgments, and controller messages use separate Gloo
process groups for prefill-to-decode and decode-to-prefill
communication.

During initialization, \textit{DepthPivot} sets the KV-cache capacity of all ranks to the smallest block count available across them, preventing capacity mismatches during handoff.

\noindent\textbf{Layer-range execution.}
The base runtime executes all \(L\) model layers in a single forward
pass. \textit{DepthPivot} extends this interface to execute an arbitrary
layer range \([\mathrm{lo},\mathrm{hi})\). It starts from the model input
when \(\mathrm{lo}=0\) and from a boundary state otherwise; it returns a
boundary state when \(\mathrm{hi}<L\) and applies the final normalization
and output head when \(\mathrm{hi}=L\). Preemption reuses this
interface, keeping the boundary state and completed-layer KV cache.

\noindent\textbf{Fused execution and CUDA graphs.}
In a fused step, the decode batch runs layers \([0,j_{\mathrm{req}})\)
and the scheduled suffix chunk joins it at layer \(j_{\mathrm{req}}\).
Context lengths, block tables, slot mappings, and KV caches remain
request-specific, so the batch shares model-weight reads without mixing
attention or KV state. The base runtime replays one CUDA
graph per decode step, assuming a fixed batch shape across layers; a
suffix chunk that joins at \(j_{\mathrm{req}}\) breaks this assumption.
\textit{DepthPivot} instead captures partial-execution graphs indexed by
layer and batch-size bucket and replays the matching segments as the
batch moves through the model. Decode-only and fused graphs share one
CUDA memory pool to limit memory overhead.

\noindent\textbf{Handoff and KV transfer.}
When the prefix layers complete, the prefill GPU hands the request to a
sender thread and moves on to the next request. The sender sends the
request header over Gloo and then, on a dedicated CUDA stream, the
boundary state followed by the prefix-layer KV cache over NCCL, so the
boundary state always arrives first. Each decode rank keeps a receive
worker and CUDA stream per prefill source, so transfers from different
sources proceed concurrently. Suffix execution starts as soon as the
boundary state arrives; the KV cache lands in a contiguous staging buffer
and is then copied into the request's paged KV blocks. CUDA events track
suffix completion and KV installation, and the request enters
token-by-token decoding only after both, without blocking the scheduling
loop.

\begin{table}[t]
\centering
\footnotesize
\setlength{\tabcolsep}{4pt}
\caption{Input and output lengths (tokens) of the workloads.}
\label{tab:workloads}
\begin{tabular}{@{}lrrrr@{}}
\toprule
& \multicolumn{2}{c}{Input} & \multicolumn{2}{c}{Output} \\
\cmidrule(lr){2-3}\cmidrule(l){4-5}
Workload & p50 & p90 & p50 & p90 \\
\midrule
Azure Code   & 1,469 & 5,511  & 13  & 52  \\
ToolAgent    & 6,563 & 19,976 & 34  & 534 \\
Synthetic    & 2,926 & 35,572 & 171 & 442 \\
Conversation & 999   & 1,398  & 203 & 428 \\
Mixed        & 3,558 & 21,607 & 27  & 464 \\
\bottomrule
\end{tabular}
    \vspace{-12pt}
\end{table}

\begin{figure*}
    \centering
    \includegraphics[width=0.78\textwidth]
    {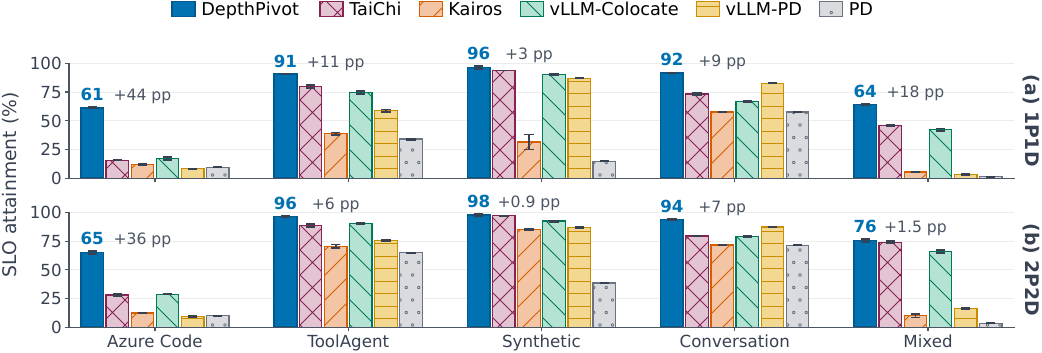}
    \vspace{-1em}
    \caption{Global SLO attainment for Qwen3-14B on the A100 testbed.
    Labels above the \textit{DepthPivot} bars report its attainment and
    its advantage over the strongest baseline. \textit{DepthPivot} improves attainment under both 1P1D and 2P2D.}
    \label{fig:main}
    \vspace{-12pt}
\end{figure*}

\noindent\textbf{Controller state reports.}
With each handoff, the decode rank sends the split controller a
fixed-size state report with its recent decode-step time, number of
active requests, smallest TPOT margin, queued suffix work, observed
suffix load, suffix-cost estimates, and free KV-cache capacity. With
multiple decode ranks, the controller uses these reports to select each
request's destination. At admission, the controller
combines the selected rank's report with the local queue state and
prefill measurements to update \(j\) and assign \(j_{\mathrm{req}}\).

\begin{figure*}
    \centering
    \includegraphics[width=0.85\textwidth]
    {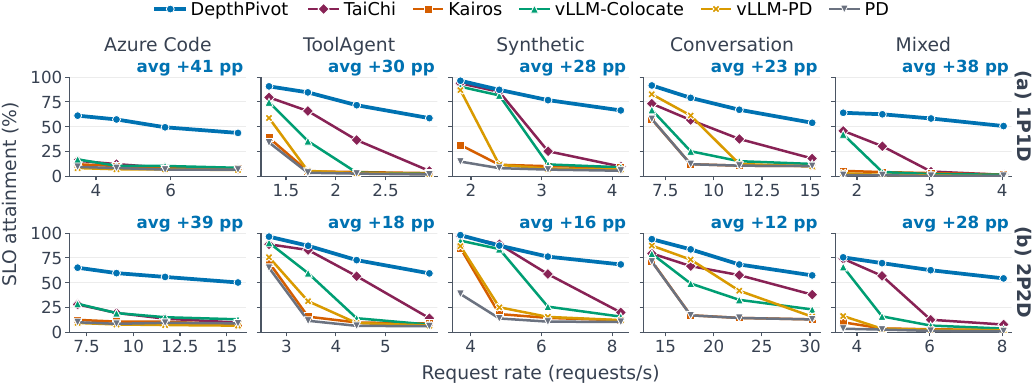}%
    \vspace{-1.15em}
    \caption{Global SLO attainment for Qwen3-14B as the request rate
    increases. The top row reports 1P1D and the bottom row reports
    2P2D. Labels give \textit{DepthPivot}'s average advantage over the
    strongest baseline across the load points.}
    \label{fig:load}
    \vspace{-12pt}
\end{figure*}

\section{Evaluation}
\label{sec:eval}

We evaluate \textit{DepthPivot} in six parts. First, we measure global SLO attainment and its gain over the strongest baseline among PD, TaiChi, vLLM-PD, vLLM-Colocate, and Kairos (Sec.~\ref{sec:eval:main}). Second, we track this gain as load rises (Sec.~\ref{sec:eval:load}). Third, we test across models and testbeds (Sec.~\ref{sec:eval:models}). Fourth, we examine the TTFT--TPOT tradeoff (Sec.~\ref{sec:eval:latency}). Fifth, we compare online control with the best workload-specific fixed split as workloads change (Sec.~\ref{sec:eval:adaptation}). Finally, we isolate the contributions of the layer split, FF-EDF, and preemption (Sec.~\ref{sec:eval:ablation}).

\subsection{Experimental Setup}
\label{sec:eval:setup}

We use two 4-GPU testbeds and two GPU configurations: 1P1D assigns one GPU to prefill and one to decode, and 2P2D assigns two GPUs to each phase. The A100 testbed is a single server on Chameleon~\cite{chameleon} with four NVIDIA A100-SXM4-80GB GPUs connected via third-generation NVLink at 800 Gb/s per direction between GPU pairs~\cite{nvidia2020a100}. It runs Qwen3-14B under 1P1D and 2P2D, and Qwen3-8B and Mistral-Small-24B (Mistral-24B) under 2P2D~\cite{qwen3,mistralsmall}. The A30 testbed has four CloudLab~\cite{cloudlab} nodes with one NVIDIA A30-24GB GPU each. The nodes connect via 200 Gb/s RoCEv2 using Mellanox ConnectX-6 NICs. It runs Qwen3-4B under 2P2D.

\noindent\textbf{Workloads.}
We evaluate five workloads (Table~\ref{tab:workloads}): three production-derived traces, Mooncake Synthetic, and Mixed. Azure Code~\cite{splitwise} has moderate prompts and short outputs; Mooncake ToolAgent~\cite{mooncake} has longer prompts and outputs; Azure Conversation has short prompts and long outputs. Mixed combines ToolAgent, Azure Code, and Synthetic.

\noindent\textbf{Baselines.}
We compare \textit{DepthPivot} with PD~\cite{distserve},
TaiChi (published as TaiJi; \citealp{wang2025prefill}), vLLM-PD~\cite{vllm}, vLLM-Colocate~\cite{sarathi}, and
Kairos~\cite{kairos}. PD and Kairos implementations run on the same
engine as \textit{DepthPivot}, so they differ from it only in policy. TaiChi uses the released
artifact~\cite{taichiartifact} based on vLLM 0.6.4, whereas vLLM-PD and vLLM-Colocate use the official vLLM 0.26.0 release. All baselines use earliest-deadline-first (EDF) scheduling. Within each testbed, all systems use the same model, GPU allocation, workload, request sequence and rate, and SLO definitions.

\noindent\textbf{SLOs and metric.}
Each request has a Strict or a Relaxed SLO. We set its
TTFT target relative to its \emph{idle latency}, defined as the
estimated time required by standard PD to process the full prompt and
transfer its KV cache without queueing or interference. A Strict
request may take up to \(3\times\) its idle latency, a Relaxed
one up to \(18\times\).

The TPOT target is \(50\,\mathrm{ms}\) for Strict requests and
\(125\,\mathrm{ms}\) for Relaxed requests, comparable to those used by prior work~\cite{wang2025prefill}.
Table~\ref{tab:slo} reports the median TTFT targets for each model and
workload. Our primary metric is \emph{global SLO attainment}, defined
as the percentage of requests that satisfy both their TTFT and TPOT
targets. We run each configuration three times and report the mean; bar charts show standard deviation as error bars, and tables report mean \(\pm\) standard deviation.
\vspace{-1em}

\subsection{End-to-End SLO Attainment}
\begin{figure*}[t]
    \centering
    \includegraphics[width=0.78\textwidth]
    {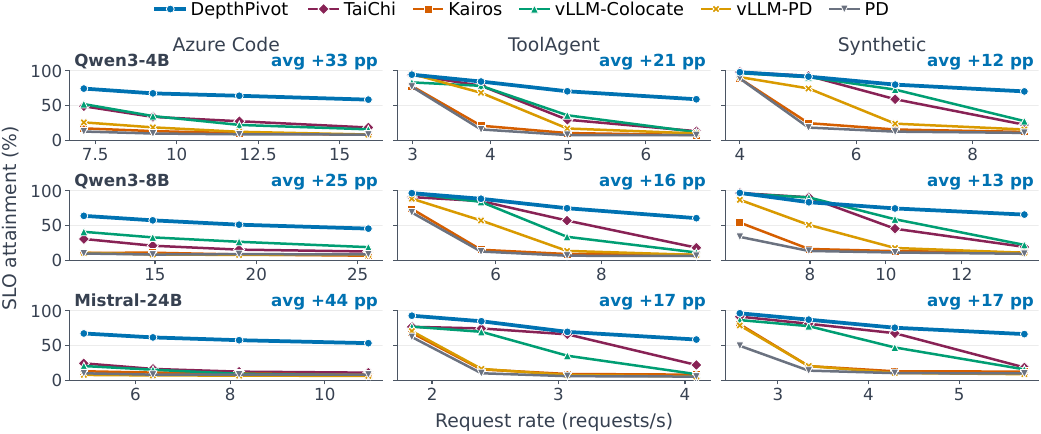}
    \vspace{-1.1em}
    \caption{Global SLO attainment for Qwen3-4B, Qwen3-8B, and Mistral-24B under 2P2D on the A30 and A100 testbeds as the request rate increases. Labels give \textit{DepthPivot}'s average advantage over the strongest baseline across the load points.}
    \label{fig:mistral-load}
    \vspace{-12pt}
\end{figure*}
\label{sec:eval:main}

We compare global SLO attainment across five workloads on Qwen3-14B. Figure~\ref{fig:main} shows that \textit{DepthPivot} has the highest attainment in every case. Under 1P1D, its gains over the strongest baseline, from largest to smallest, are \(44\) percentage points (pp) over vLLM-Colocate on Azure Code, \(18\) and \(11\) over TaiChi on Mixed and ToolAgent, \(9\) over vLLM-PD on Conversation, and \(3\) over TaiChi on Synthetic. Under 2P2D, the gains are \(36\) over vLLM-Colocate on Azure Code, \(7\) over vLLM-PD on Conversation, \(6\) over vLLM-Colocate on ToolAgent, and \(1.5\) and \(0.9\) over TaiChi on Mixed and Synthetic. No single baseline is strongest across workloads. Azure Code has the largest gain in both configurations: its short outputs leave more spare decode capacity, so an earlier split pays off (Sec.~\ref{sec:background:axis}). The small 2P2D gain on Synthetic reflects that TaiChi already meets the SLOs for \(97\%\) of requests. \textit{DepthPivot} thus improves SLO attainment across workloads in both configurations.

\begin{table}[t]
\centering
\footnotesize
\setlength{\tabcolsep}{3pt}
\caption{Median TTFT targets and TPOT targets per SLO class (Conversation and Mixed run only on Qwen3-14B).}
\label{tab:slo}
\resizebox{\columnwidth}{!}{%
\begin{tabular}{@{}lcccccccc@{}}
\toprule
& \multicolumn{2}{c}{Qwen3-4B}
& \multicolumn{2}{c}{Qwen3-8B}
& \multicolumn{2}{c}{Qwen3-14B}
& \multicolumn{2}{c}{Mistral-24B} \\
\cmidrule(lr){2-3}
\cmidrule(lr){4-5}
\cmidrule(lr){6-7}
\cmidrule(lr){8-9}
TTFT (s)
& Strict & Relaxed
& Strict & Relaxed
& Strict & Relaxed
& Strict & Relaxed \\
\midrule
Azure Code
& 1.0 & 5.7
& 0.6 & 3.7
& 0.9 & 5.2
& 1.1 & 6.9 \\
ToolAgent
& 3.0 & 17.5
& 1.9 & 11.2
& 3.0 & 17.8
& 4.2 & 24.9 \\
Synthetic
& 1.5 & 9.0
& 1.0 & 5.9
& 1.4 & 8.8
& 2.0 & 12.0 \\
Conversation
& -- & --
& -- & --
& 0.7 & 4.1
& -- & -- \\
Mixed
& -- & --
& -- & --
& 3.0 & 5.8
& -- & -- \\
\midrule
TPOT (ms)
& 50 & 125
& 50 & 125
& 50 & 125
& 50 & 125 \\
\bottomrule
\end{tabular}
}
    \vspace{-12pt}
\end{table}

\subsection{Behavior Under Increasing Load}
\label{sec:eval:load}

Figure~\ref{fig:load} varies the request rate across five workloads for Qwen3-14B under both 1P1D and 2P2D.
\textit{DepthPivot}'s average gain over the strongest baseline ranges
from \(23\) to \(41\)~pp under 1P1D and from \(12\)
to \(39\) under 2P2D. On Synthetic under 2P2D, TaiChi leads by \(1.3\)~pp
at a low-load point. TaiChi uses all four GPUs for prefill,
whereas \textit{DepthPivot} limits prefill work on the decode GPUs
to protect TPOT. Consequently, some long prompts miss their TTFT
targets, while TaiChi serves them sooner but incurs more TPOT
violations. Averaged over all tested loads on this workload, \textit{DepthPivot} still leads by \(16\)~pp. As load increases, \textit{DepthPivot}'s gain grows on most workloads.

\begin{table}[t]
\vspace{-1em}
\centering
\footnotesize
\setlength{\tabcolsep}{3pt}
\caption{\textit{DepthPivot} vs.\ the best workload-specific fixed split \(j^\star\) selected offline (with FF-EDF and preemption; Qwen3-14B, 2P2D).}
\label{tab:workload-dependent-cut}
\begin{tabular}{@{}lcccc@{}}
\toprule
Workload &
\(j^\star\) &
Best \(j^\star\) (\%) &
\textit{DepthPivot} (\%) &
Gap (pp) \\
\midrule
ToolAgent
& 40
& 94.0{\scriptsize$\pm$0.2}
& 96.4{\scriptsize$\pm$0.2}
& $+2.4$ \\
Azure Code
& 34
& 67.8{\scriptsize$\pm$0.8}
& 65.1{\scriptsize$\pm$1.3}
& $-2.7$ \\
Synthetic
& 40
& 96.7{\scriptsize$\pm$0.2}
& 97.9{\scriptsize$\pm$0.9}
& $+1.2$ \\
\bottomrule
\end{tabular}
    \vspace{-12pt}
\end{table}

\subsection{Results Across Models and Testbeds}
\label{sec:eval:models}

Figure~\ref{fig:mistral-load} shows similar trends as load increases
for Qwen3-4B on the A30 testbed and Qwen3-8B and Mistral-24B on
the A100 testbed, all under 2P2D. Across the tested load points,
\textit{DepthPivot}'s average gain over the strongest baseline ranges
from \(12\) to \(33\)~pp for Qwen3-4B,
\(13\) to \(25\) for Qwen3-8B, and \(17\) to \(44\) for Mistral-24B.
\textit{DepthPivot} is outperformed only at a few low- and moderate-load points, by at most \(1.1\)~pp. The exception is Qwen3-8B Synthetic at \(8.0\) requests/s, where TaiChi and vLLM-Colocate lead by \(7.1\) and \(6.9\)~pp. As in Sec.~\ref{sec:eval:load}, both use all four GPUs for prefill and serve long prompts sooner, whereas \textit{DepthPivot} limits prefill on the decode GPUs to protect TPOT. These results show that \textit{DepthPivot}'s benefits persist across
model sizes and testbeds with different GPUs and interconnects.

\subsection{TTFT--TPOT Tradeoff}
\label{sec:eval:latency}
\vspace{-0.3em}

\textit{DepthPivot} manages the tradeoff between TTFT and TPOT:
moving prefill work to the decode GPUs can reduce prefill waiting
time, but can also delay ongoing decoding. The layer split
and dynamic chunk sizing control this tradeoff, using spare
TPOT margin to improve TTFT.

\begin{figure}[!t]
    \centering
    \includegraphics[width=0.82\columnwidth]
    {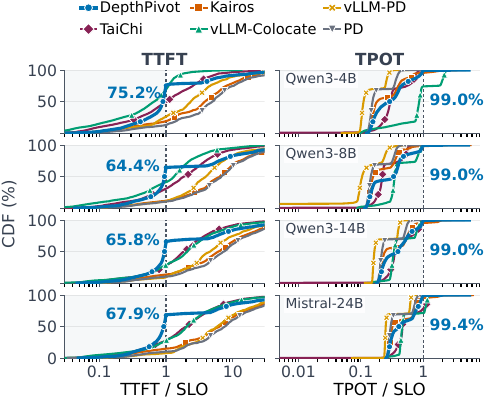}
    \vspace{-1em}
    \caption{TTFT and TPOT distributions for Qwen3-4B, Qwen3-8B, Qwen3-14B, and Mistral-24B on Azure Code under 2P2D.}
    \label{fig:cdf-2p2d}
    \vspace{-12pt}
\end{figure}

Figure~\ref{fig:cdf-2p2d} illustrates this tradeoff on Azure Code
under 2P2D. Each latency is normalized by its corresponding SLO
target, so values at or below \(1\) satisfy the target.
\textit{DepthPivot} meets the TTFT targets for \(75.2\%\), \(64.4\%\),
\(65.8\%\), and \(67.9\%\) of requests on Qwen3-4B, Qwen3-8B,
Qwen3-14B, and Mistral-24B, respectively, exceeding the baselines
for each model. TPOT attainment remains at \(99.0\%\)--\(99.4\%\) despite added
prefill on decode GPUs. Splitting prompt computation onto decode GPUs thus improves TTFT while preserving TPOT attainment.

\begin{table*}[htbp]
\centering
\footnotesize
\setlength{\tabcolsep}{3pt}
\renewcommand{\arraystretch}{0.9}

\caption{Ablation on Qwen3-14B (2P2D). EDF with fixed placement is standard PD; the last row is the full \textit{DepthPivot}.}
\label{tab:ablation}
\vspace{0.25em}

\begin{tabular}{lllccccccc}
\toprule
& & & & \multicolumn{3}{c}{ToolAgent} & \multicolumn{3}{c}{Synthetic} \\
\cmidrule(lr){5-7} \cmidrule(lr){8-10}
Scheduler & \multicolumn{2}{c}{Split} & Preemption &
SLO (\%) & TTFT (\%) & TPOT (\%) &
SLO (\%) & TTFT (\%) & TPOT (\%) \\
\midrule
EDF & Fixed & $j=L$ & \ding{55} & 64.8{\scriptsize$\pm$0.1} & 64.9{\scriptsize$\pm$0.0} & \textbf{99.9}{\scriptsize$\pm$0.1} & 39.3{\scriptsize$\pm$0.3} & 39.4{\scriptsize$\pm$0.4} & 99.8{\scriptsize$\pm$0.1} \\
 & Endpoints & $j\in\{0,L\}$ & \ding{55} & 66.2{\scriptsize$\pm$5.9} & 68.1{\scriptsize$\pm$6.1} & 96.5{\scriptsize$\pm$2.6} & 53.2{\scriptsize$\pm$6.1} & 53.6{\scriptsize$\pm$6.1} & 99.5{\scriptsize$\pm$0.4} \\
 & Layer split & $0\le j\le L$ & \ding{55} & \textbf{90.6}{\scriptsize$\pm$1.0} & \textbf{90.8}{\scriptsize$\pm$0.9} & \textbf{99.9}{\scriptsize$\pm$0.2} & \textbf{85.1}{\scriptsize$\pm$6.3} & \textbf{85.2}{\scriptsize$\pm$6.4} & \textbf{99.9}{\scriptsize$\pm$0.1} \\
\midrule
FF-EDF & Fixed & $j=L$ & \ding{55} & 92.4{\scriptsize$\pm$0.1} & 92.8{\scriptsize$\pm$0.1} & 99.6{\scriptsize$\pm$0.1} & 88.0{\scriptsize$\pm$0.4} & 88.3{\scriptsize$\pm$0.3} & \textbf{99.8}{\scriptsize$\pm$0.2} \\
 & Endpoints & $j\in\{0,L\}$ & \ding{55} & 91.0{\scriptsize$\pm$0.7} & 92.4{\scriptsize$\pm$0.4} & 98.3{\scriptsize$\pm$0.4} & 87.2{\scriptsize$\pm$0.9} & 87.9{\scriptsize$\pm$0.8} & 95.7{\scriptsize$\pm$2.7} \\
 & Layer split & $0\le j\le L$ & \ding{55} & 95.8{\scriptsize$\pm$0.4} & 95.9{\scriptsize$\pm$0.3} & 99.9{\scriptsize$\pm$0.1} & 88.6{\scriptsize$\pm$1.2} & 88.8{\scriptsize$\pm$1.2} & 99.7{\scriptsize$\pm$0.1} \\
 & Layer split & $0\le j\le L$ & \ding{51} & \textbf{96.4}{\scriptsize$\pm$0.2} & \textbf{96.4}{\scriptsize$\pm$0.2} & \textbf{100.0}{\scriptsize$\pm$0.0} & \textbf{97.9}{\scriptsize$\pm$0.9} & \textbf{98.1}{\scriptsize$\pm$0.8} & \textbf{99.8}{\scriptsize$\pm$0.1} \\
\bottomrule
\end{tabular}
    \vspace{-12pt}
\end{table*}

\subsection{Online Split Adaptation}
\label{sec:eval:adaptation}

The best fixed split varies by workload
(Sec.~\ref{sec:background:axis}), so it needs offline tuning
and may fail as workloads change. We test whether the controller
matches this split and adapts.

\paragraph{Comparison with workload-specific fixed splits.}
Table~\ref{tab:workload-dependent-cut} compares \textit{DepthPivot} with the best
fixed split selected offline for each workload. \textit{DepthPivot}
exceeds it by \(2.4\) and \(1.2\)~pp on ToolAgent and
Synthetic and is \(2.7\) lower on Azure Code, without any offline tuning.

\begin{figure}[!htbp]
    \centering
    \includegraphics[width=0.78\columnwidth]
    {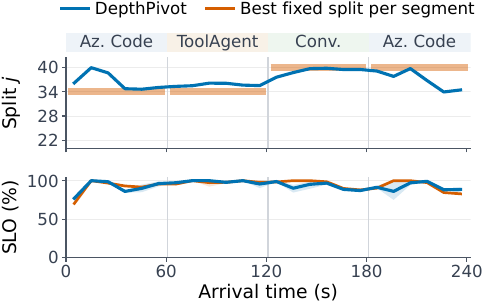}
    \vspace{-1em}
    \caption{Split \(j\) (top) and global SLO attainment (bottom) for Qwen3-14B as workloads change under 2P2D, compared with an offline fixed split selected for each segment.}
    \label{fig:adaptation}
    \vspace{-12pt}
    \vspace{-0.5em}
\end{figure}

\paragraph{Adaptation to workload changes.}
We evaluate a trace that switches among short segments of the three production-derived workloads, whose best fixed splits may differ from those in Table~\ref{tab:workload-dependent-cut}. Figure~\ref{fig:adaptation} compares \textit{DepthPivot} with the best offline fixed split for each segment.
\textit{DepthPivot} adjusts its split online and achieves SLO
attainment close to this reference (92.0\% vs.\ 93.2\% over the
trace). This removes the need for offline split tuning, even as workloads change.

\subsection{Ablation}
\label{sec:eval:ablation}

Table~\ref{tab:ablation} isolates the contribution of the layer split, FF-EDF, and
preemption on ToolAgent and Synthetic. For each scheduler, we
compare fixed placement (\(j=L\)), endpoints (\(j\in\{0,L\}\)),
and the layer split. Endpoint-only placement uses the same controller
but limits \(j\) to \(L\) (standard PD) or \(0\) (whole-request
chunked prefill on the decode GPU). Only the full \textit{DepthPivot}
enables preemption.

Under EDF, the layer split alone improves global SLO attainment
over standard PD by \(25.8\)~pp on ToolAgent and \(45.8\) on
Synthetic, while achieving TPOT attainment of \(99.9\%\) on both
workloads. This isolates the benefit of splitting prefill between the
pools under EDF.

FF-EDF alone yields similar gains: with \(j=L\), replacing EDF with
FF-EDF improves global attainment by \(27.6\)~pp on ToolAgent and
\(48.7\) on Synthetic. Each mechanism alone thus brings a large gain.

With FF-EDF, the two workloads highlight different component
benefits. On ToolAgent, the layer split adds \(4.8\)~pp over endpoint-only placement, while preemption
adds a further \(0.6\). On Synthetic, the corresponding gains are
\(1.4\) and \(9.3\)~pp. Overall, the layer split and FF-EDF provide large, complementary gains: FF-EDF chooses request order, while splitting moves prompt computation to decode GPUs, adding prefill capacity that scheduling alone cannot add. Preemption adds further gains, mostly on Synthetic. The full system performs best on both workloads, attaining \(96.4\%\) on ToolAgent and \(97.9\%\) on Synthetic.

\section{Related Work}
\label{sec:related}

\paragraph{Disaggregated LLM serving.}
Splitwise~\cite{splitwise}, DistServe~\cite{distserve}, and
Mooncake~\cite{mooncake} hand off after all \(L\) layers.
TaiChi~\cite{wang2025prefill} combines prefill-heavy and
decode-heavy instances; Kairos~\cite{kairos} sends whole requests
to decode GPUs as chunked prefill. Both run full-depth prefill in
one pool, and BanaServe~\cite{banaserve} migrates layer weights
between pools; \textit{DepthPivot} splits prefill at layer \(j\)
across pools without moving weights.

\vspace{-0.5em}
\paragraph{Prompt partitioning.}
Sarathi~\cite{sarathi} chunks prefill by tokens on one GPU. Cronus~\cite{cronus} and Libra~\cite{libra} split a request at
a token boundary across GPUs, so the second GPU needs the earlier
tokens' KV cache in all \(L\) layers. A layer split instead starts the
suffix from the hidden states entering layer \(j\); the prefix KV cache is
needed only for decoding and is sent asynchronously. Layered
Prefill~\cite{layeredprefill} also partitions by layer, but targets MoE
models in colocated serving, interleaving layer groups with decoding on
the same GPUs to avoid reloading expert weights.



\section{Conclusion}
\label{sec:conclusion}

Fixing the handoff at \(j=L\) limits redistribution of prompt work
between GPU pools. \textit{DepthPivot} instead chooses the boundary per
request and sizes suffix chunks dynamically, using spare TPOT margin
to improve TTFT.

Our evaluation shows that \textit{DepthPivot} improves average global
SLO attainment across workloads, models, and testbeds.
Its online controller also adapts to workload changes, staying
close to an offline reference tuned per segment.
These results support \textit{DepthPivot}'s use of the handoff boundary to
share prefill work as system conditions change.

\bibliographystyle{mlsys2025}
\bibliography{example_paper}

@inproceedings{distserve,
  title={{DistServe}: Disaggregating Prefill and Decoding for Goodput-optimized Large Language Model Serving},
  author={Zhong, Yinmin and Liu, Shengyu and Chen, Junda and Hu, Jianbo and Zhu, Yibo and Liu, Xuanzhe and Jin, Xin and Zhang, Hao},
  booktitle={OSDI},
  year={2024}
}

@inproceedings{splitwise,
  title={Splitwise: Efficient Generative {LLM} Inference Using Phase Splitting},
  author={Patel, Pratyush and Choukse, Esha and Zhang, Chaojie and Shah, Aashaka and Goiri, {\'I}{\~n}igo and Maleki, Saeed and Bianchini, Ricardo},
  booktitle={ISCA},
  year={2024}
}

@inproceedings{mooncake,
  title={Mooncake: Trading More Storage for Less Computation --- A {KVCache}-centric Architecture for Serving {LLM} Chatbot},
  author={Qin, Ruoyu and Li, Zheming and He, Weiran and Cui, Jialei and Ren, Feng and Zhang, Mingxing and Wu, Yongwei and Zheng, Weimin and Xu, Xinran},
  booktitle={FAST},
  year={2025}
}

@inproceedings{sarathi,
  title={Taming Throughput-Latency Tradeoff in {LLM} Inference with {Sarathi-Serve}},
  author={Agrawal, Amey and Kedia, Nitin and Panwar, Ashish and Mohan, Jayashree and Kwatra, Nipun and Gulavani, Bhargav and Tumanov, Alexey and Ramjee, Ramachandran},
  booktitle={OSDI},
  year={2024}
}

@inproceedings{qlm,
  title={Queue Management for {SLO}-Oriented Large Language Model Serving},
  author={Patke, Archit and Reddy, Dhemath and Jha, Saurabh and Qiu, Haoran and Pinto, Christian and Narayanaswami, Chandra and Kalbarczyk, Zbigniew and Iyer, Ravishankar},
  booktitle={SoCC},
  year={2024}
}

@article{niyama,
  title={Niyama: Breaking the Silos of {LLM} Inference Serving},
  author={Goel, Kanishk and Mohan, Jayashree and Kwatra, Nipun and Anupindi, Ravi Shreyas and Ramjee, Ramachandran},
  journal={arXiv:2503.22562},
  year={2025}
}

@inproceedings{scorpio,
  title={{Scorpio}: Serving Right Requests at the Right Time for Heterogeneous {SLOs} in {LLM} Inference},
  author={Tang, Yinghao and Lan, Tingfeng and Pan, Bo and Huang, Xiuqi and Lu, Hui and Chen, Wei},
  booktitle={WISE},
  year={2026}
}

@article{kairos,
  title={Towards Load-Aware Prefill Deflection for Disaggregated {LLM} Serving},
  author={Arun, Shrikara and Parayil, Anjaly and Bharadwaj, Srikant and St. Amant, Renee and R{\"u}hle, Victor},
  journal={arXiv:2607.02043},
  year={2026}
}

@article{cronus,
  title={Cronus: Efficient {LLM} Inference on Heterogeneous {GPU} Clusters via Partially Disaggregated Prefill},
  author={Liu, Yunzhao and Xu, Qiang and Hu, Y. Charlie},
  journal={arXiv:2509.17357},
  year={2025}
}

@article{banaserve,
  title={{BanaServe}: Unified {KV} Cache and Dynamic Module Migration for Balancing Disaggregated {LLM} Serving in {AI} Infrastructure},
  author={He, Yiyuan and Xu, Minxian and Wu, Jingfeng and Hu, Jianmin and Ma, Chong and Shen, Min and Chen, Le and Xu, Chengzhong and Qu, Lin and Ye, Kejiang},
  journal={Software: Practice and Experience},
  year={2026}
}

@inproceedings{layeredprefill,
  title={From Tokens to Layers: Redefining Stall-Free Scheduling for {MoE} Serving with Layered Prefill},
  author={Lee, Gunjun and Kim, Jiwon and Park, Jaiyoung and Lee, Younjoo and Ahn, Jung Ho},
  booktitle={MLSys},
  year={2026}
}

@inproceedings{vllm,
  title={Efficient Memory Management for Large Language Model Serving with {PagedAttention}},
  author={Kwon, Woosuk and Li, Zhuohan and Zhuang, Siyuan and Sheng, Ying and Zheng, Lianmin and Yu, Cody Hao and Gonzalez, Joseph E. and Zhang, Hao and Stoica, Ion},
  booktitle={SOSP},
  year={2023}
}

@techreport{nvidia2020a100,
  author      = {{NVIDIA Corporation}},
  title       = {{NVIDIA A100 Tensor Core GPU Architecture}},
  institution = {NVIDIA Corporation},
  type        = {White Paper},
  year        = {2020},
  url         = {https://images.nvidia.com/aem-dam/en-zz/Solutions/data-center/nvidia-ampere-architecture-whitepaper.pdf}
}

@misc{taichiartifact,
  author       = {Wang, Chao and Zuo, Pengfei and Chen, Zhangyu and Liang, Yunkai and Yu, Zhou and Yang, Ming-Chang},
  title        = {{TaiChi}: Artifact for Prefill-Decode Aggregation or Disaggregation? {U}nifying Both for Goodput-Optimized {LLM} Serving},
  year         = {2026},
  howpublished = {Zenodo, \url{https://doi.org/10.5281/zenodo.22109762}}
}

@inproceedings{wang2025prefill,
  title={{TaiJi}: Unifying Prefill-Decode Disaggregation and Aggregation for Goodput-Optimized {LLM} Serving},
  author={Wang, Chao and Zuo, Pengfei and Chen, Zhangyu and Liang, Yunkai and Yu, Zhou and Yang, Ming-Chang},
  booktitle={SC},
  year={2026},
  note={arXiv:2508.01989}
}

@inproceedings{libra,
  title={{Libra}: Flexible Request Partitioning and Scheduling for Serving Unbalanced and Dynamic {LLM} Workloads},
  author={Ruan, Chaoyi and Chen, Yinhe and Tian, Dongqi and Shi, Yandong and Wu, Yongji and Li, Jialin and Li, Cheng},
  booktitle={NSDI},
  year={2026}
}

@inproceedings{chameleon,
  author    = {Kate Keahey and Jason Anderson and Zhuo Zhen and Pierre Riteau and Paul Ruth and Dan Stanzione and Mert Cevik and Jacob Colleran and Haryadi S. Gunawi and Cody Hammock and Joe Mambretti and Alexander Barnes and Fran{\c{c}}ois Halbah and Alex Rocha and Joe Stubbs},
  title     = {Lessons Learned from the {Chameleon} Testbed},
  booktitle = {USENIX ATC},
  year      = {2020}
}

@inproceedings{cloudlab,
  author    = {Dmitry Duplyakin and Robert Ricci and Aleksander Maricq and Gary Wong and Jonathon Duerig and Eric Eide and Leigh Stoller and Mike Hibler and David Johnson and Kirk Webb and Aditya Akella and Kuangching Wang and Glenn Ricart and Larry Landweber and Chip Elliott and Michael Zink and Emmanuel Cecchet and Snigdhaswin Kar and Prabodh Mishra},
  title     = {The Design and Operation of {CloudLab}},
  booktitle = {USENIX ATC},
  year      = {2019}
}

@article{qwen3,
  title={{Qwen3} Technical Report},
  author={Yang, An and Li, Anfeng and Yang, Baosong and Zhang, Beichen and Hui, Binyuan and Zheng, Bo and Yu, Bowen and Gao, Chang and Huang, Chengen and Lv, Chenxu and Zheng, Chujie and Liu, Dayiheng and Zhou, Fan and Huang, Fei and Hu, Feng and Ge, Hao and Wei, Haoran and Lin, Huan and Tang, Jialong and Yang, Jian and Tu, Jianhong and Zhang, Jianwei and Yang, Jianxin and Yang, Jiaxi and Zhou, Jing and Zhou, Jingren and Lin, Junyang and Dang, Kai and Bao, Keqin and Yang, Kexin and Yu, Le and Deng, Lianghao and Li, Mei and Xue, Mingfeng and Li, Mingze and Zhang, Pei and Wang, Peng and Zhu, Qin and Men, Rui and Gao, Ruize and Liu, Shixuan and Luo, Shuang and Li, Tianhao and Tang, Tianyi and Yin, Wenbiao and Ren, Xingzhang and Wang, Xinyu and Zhang, Xinyu and Ren, Xuancheng and Fan, Yang and Su, Yang and Zhang, Yichang and Zhang, Yinger and Wan, Yu and Liu, Yuqiong and Wang, Zekun and Cui, Zeyu and Zhang, Zhenru and Zhou, Zhipeng and Qiu, Zihan},
  journal={arXiv:2505.09388},
  year={2025}
}

@misc{mistralsmall,
  author       = {{Mistral AI}},
  title        = {{Mistral-Small-24B-Instruct-2501}},
  year         = {2025},
  howpublished = {\url{https://huggingface.co/mistralai/Mistral-Small-24B-Instruct-2501}}
}

\end{document}